\documentclass[11pt]{amsart}
\usepackage[utf8]{inputenc}
\usepackage[T1]{fontenc}
\usepackage[a4paper,margin=2.8cm]{geometry}
\usepackage{amssymb,microtype,booktabs}
\usepackage{tikz}
\usetikzlibrary{decorations.pathreplacing}
\usepackage{hyperref}
\definecolor{linkblue}{rgb}{0,0,0.55}
\hypersetup{colorlinks=true,allcolors=linkblue}
\hypersetup{pdftitle={The Exact Minimum Distance of the Two-Dimensional Sobol' Sequence},pdfauthor={Tianyu Huang}}
\newtheorem{theorem}{Theorem}[section]
\newtheorem{lemma}[theorem]{Lemma}
\newtheorem{proposition}[theorem]{Proposition}
\newtheorem{corollary}[theorem]{Corollary}
\numberwithin{equation}{section}
\newcommand{\F}{\mathbb F_2}

\newcommand{\one}{\mathbf 1}
\newcommand{\e}{\mathbf e}
\newcommand{\f}{\mathbf f}
\newcommand{\val}[1]{\langle #1\rangle}
\newcommand{\norm}[1]{\lVert #1\rVert_\infty}
\newcommand{\ima}[1]{\hat{#1}}
\title{The Exact Minimum Distance of the Two-Dimensional Sobol' Sequence}
\author{Tianyu Huang}
\thanks{MIT CSAIL. \textit{E-mail:} \texttt{tianyuh@mit.edu}}

\begin{document}
\begin{abstract}
We determine the minimum distance $d(N)$, in the maximum norm, of the first $N$ points of the two-dimensional Sobol' sequence, in radical-inverse order, for every $N\ge2$. For $N=2^m$ this is a theorem of Suzuki. We deduce that $\frac12N^{-1}<d(N)<2^{1/4}N^{-3/4}$ with best possible constants, and we prove Suzuki's conjecture on the pairs of points at which the minimum distance drops.
\end{abstract}
\maketitle

\section{Introduction}\label{sec:intro}

For $m\ge0$ let $P_m$ be the $m\times m$ matrix over $\F$ with entries $\binom ji\bmod2$, where the rows $i$ and the columns $j$ are numbered from $0$ to $m-1$. This is \emph{Pascal's matrix} modulo~$2$. In sums of numbers we read the elements of $\F$ as the integers $0$ and $1$. An integer $0\le n<2^m$ has the digit vector $\vec n=(n_0,\dots,n_{m-1})\in\F^m$, where $n=\sum_{i<m}n_i2^i$. For $u\in\F^m$ put $\phi(u)=\sum_{i<m}u_i2^{-i-1}$. The \emph{two-dimensional Sobol' sequence}~\cite{sobol} is
\begin{equation}\label{sobol}
x_n=\bigl(\phi(\vec n),\phi(P_m\vec n)\bigr)\in[0,1)^2,\qquad n=0,1,2,\dots,
\end{equation}
where $m\ge0$ is any integer with $n<2^m$. Since $P_m$ is upper triangular, a larger $m$ only adds zeros to $\vec n$ and to $P_m\vec n$, and $x_n$ does not depend on $m$.

The first coordinate $\phi(\vec n)=\sum_{i<m}n_i2^{-i-1}$ of $x_n$ is the \emph{radical inverse} of $n$ in base~$2$: the binary digits of $n$ are reflected at the binary point. We say that~\eqref{sobol} lists the points in \emph{radical-inverse order}. This order is used throughout the paper. Some implementations use the \emph{Gray-code order} instead, in which the point with the index $n$ is $x_{n'}$, where $n'$ is the bitwise sum modulo~$2$ of $n$ and $\lfloor n/2\rfloor$. For $N=2^m$ the first $N$ points are the same set in both orders~\cite[Section~2]{suzuki}, but for other $N$ the minimum distance can depend on the order: for $N=10$ it is $\frac1{16}$ in radical-inverse order and $\frac18$ in Gray-code order.

For $N\ge2$ let
\[
d(N)=\min_{0\le p<q<N}\norm{x_p-x_q},\qquad \rho(N)=\tfrac12d(N)
\]
be the \emph{minimum distance} and the \emph{separation radius} of the first $N$ points, where $\norm{\cdot}$ is the maximum norm. In~\cite{suzuki} the separation radius is denoted by $q_\infty$, and $\rho_\infty$ has another meaning.

Any $N$ points in $[0,1]^2$ have separation radius $O(N^{-1/2})$. Sobol' and Shukhman~\cite{sobshu} suggested, on numerical evidence, that the Sobol' sequence attains this rate. Goda~\cite[Theorem~2.2]{goda} disproved this: if the distance is measured in the Euclidean norm, then the separation radius is $2^{-1/2}(N+1)^{-1}$ for $N=2^m-1$, $m=2^k-1$, $k\ge2$. Dick, Goda and Suzuki~\cite[Theorem~4.2]{dgs} proved $\rho(N)\le1/N$ for $N=2^{2^k}$, $k\ge0$. By a preprint of Gr\"unschlo\ss~\cite[Corollary~13]{gruenschloss}, in no dimension $s\ge2$ does the separation radius of a Sobol' sequence keep the rate $N^{-1/s}$; for $s=2$ this is Goda's result. Suzuki~\cite[Theorem~1.1, Corollary~1.3]{suzuki} determined $\rho(2^m)$ for every $m\ge1$ and deduced
\[
\rho(N)\le2^{-1/2}N^{-3/4}\quad(N\ge2),\qquad \rho(N)\le2^{-3/4}N^{-3/4}\quad(N\ge64).
\]
For general $N$, Suzuki considered the following pairs $(p,q)$, which we call \emph{candidates}. Here and below, $v$ and $w$ are integers, $V=2^v$ and $W=2^w$.
\begin{equation}\label{cand}
\begin{array}{clllll}
&\ p&\ q&\norm{x_p-x_q}&\\[3pt]
\text{(i)}_v&\ 1&\ 2^{V-1}+1&2^{-V}&(v\ge2)\\[2pt]
\text{(ii)}_v&\ 2^{V/2-1}&\ 2^{V-1}-2^{V/2}&2^{-V+1}&(v\ge2)\\[2pt]
\text{(iii)}_v&\ 2^{V+1}-8&\ 2^{V+1}+4&3\cdot2^{-V-2}&(v\ge2)\\[2pt]
\text{(iv)}_{v,w}&\ 2^{V+W-1}+2^{V-1}&\ 2^{V+W}-2^V&2^{-V-W+1}&(v>w\ge1)
\end{array}
\end{equation}
In each case $p<q$. For a pair $(p,q)$ with $p<q$ we call $q$ the \emph{larger index} and $\norm{x_p-x_q}$ the \emph{distance} of the pair. Half of the distance of each candidate is computed in~\cite[Theorem~4.1]{suzuki}. We say that the minimum distance \emph{drops} at $(p,q)$ if $d(q+1)<d(q)$ and $\norm{x_p-x_q}=d(q+1)$. Suzuki conjectured~\cite[end of Section~4]{suzuki} that, for $q\ge4$, it drops exactly at the candidates; in the words of that paper, a pair updates the minimum distance if and only if it is one of the candidates. We prove this conjecture.

\begin{theorem}\label{thm:conj}
Let $0\le p<q$ and $q\ge4$. Then $(p,q)$ is a candidate if and only if
\[
d(q+1)<d(q)\quad\text{and}\quad\norm{x_p-x_q}=d(q+1).
\]
\end{theorem}

The strict inequality is essential: the pair $(3,5)$ has the same distance $\frac18$ as $(2,4)$, which is the candidate (ii)$_2$ in~\eqref{cand}, but it is not a candidate.

\begin{figure}[ht]
\centering
\begin{tikzpicture}[line cap=round,font=\footnotesize]
\draw[thin] (0,0) rectangle (11.880,-6.800);
\draw[thin] (0.000,-6.800) -- ++(0,.08);\node[below] at (0.000,-6.800) {$2^{0}$};
\draw[thin] (1.440,-6.800) -- ++(0,.08);\node[below] at (1.440,-6.800) {$2^{4}$};
\draw[thin] (2.880,-6.800) -- ++(0,.08);\node[below] at (2.880,-6.800) {$2^{8}$};
\draw[thin] (4.320,-6.800) -- ++(0,.08);\node[below] at (4.320,-6.800) {$2^{12}$};
\draw[thin] (5.760,-6.800) -- ++(0,.08);\node[below] at (5.760,-6.800) {$2^{16}$};
\draw[thin] (7.200,-6.800) -- ++(0,.08);\node[below] at (7.200,-6.800) {$2^{20}$};
\draw[thin] (8.640,-6.800) -- ++(0,.08);\node[below] at (8.640,-6.800) {$2^{24}$};
\draw[thin] (10.080,-6.800) -- ++(0,.08);\node[below] at (10.080,-6.800) {$2^{28}$};
\draw[thin] (11.520,-6.800) -- ++(0,.08);\node[below] at (11.520,-6.800) {$2^{32}$};
\draw[thin] (0.000,0.000) -- ++(.08,0);\node[left] at (0.000,0.000) {$2^{0}$};
\draw[thin] (0.000,-0.800) -- ++(.08,0);\node[left] at (0.000,-0.800) {$2^{-4}$};
\draw[thin] (0.000,-1.600) -- ++(.08,0);\node[left] at (0.000,-1.600) {$2^{-8}$};
\draw[thin] (0.000,-2.400) -- ++(.08,0);\node[left] at (0.000,-2.400) {$2^{-12}$};
\draw[thin] (0.000,-3.200) -- ++(.08,0);\node[left] at (0.000,-3.200) {$2^{-16}$};
\draw[thin] (0.000,-4.000) -- ++(.08,0);\node[left] at (0.000,-4.000) {$2^{-20}$};
\draw[thin] (0.000,-4.800) -- ++(.08,0);\node[left] at (0.000,-4.800) {$2^{-24}$};
\draw[thin] (0.000,-5.600) -- ++(.08,0);\node[left] at (0.000,-5.600) {$2^{-28}$};
\draw[thin] (0.000,-6.400) -- ++(.08,0);\node[left] at (0.000,-6.400) {$2^{-32}$};
\draw[densely dashed] (0.360,-0.100) -- (11.880,-4.900);
\draw[densely dashed] (0.360,-0.400) -- (11.880,-6.800);
\node[above right,inner sep=2pt] at (6.840,-2.800) {$2^{1/4}N^{-3/4}$};
\node[below left,inner sep=2pt] at (5.184,-3.160) {$\frac12N^{-1}$};
\draw[thick] (0.360,-0.200) -- (0.571,-0.200) -- (0.571,-0.400) -- (0.836,-0.400) -- (0.836,-0.600) -- (1.196,-0.600) -- (1.196,-0.800) -- (1.875,-0.800) -- (1.875,-0.883) -- (2.021,-0.883) -- (2.021,-1.000) -- (2.455,-1.000) -- (2.455,-1.400) -- (2.528,-1.400) -- (2.528,-1.600) -- (3.245,-1.600) -- (3.245,-1.683) -- (3.451,-1.683) -- (3.451,-1.800) -- (4.287,-1.800) -- (4.287,-2.200) -- (5.396,-2.200) -- (5.396,-3.000) -- (5.400,-3.000) -- (5.400,-3.200) -- (6.120,-3.200) -- (6.120,-3.283) -- (6.331,-3.283) -- (6.331,-3.400) -- (7.166,-3.400) -- (7.166,-3.800) -- (8.638,-3.800) -- (8.638,-4.600) -- (11.160,-4.600) -- (11.160,-6.200) -- (11.160,-6.200) -- (11.160,-6.400) -- (11.880,-6.400);
\filldraw[fill=white] (1.196,-0.800) circle (1.7pt);
\filldraw[fill=white] (2.528,-1.600) circle (1.7pt);
\filldraw[fill=white] (5.400,-3.200) circle (1.7pt);
\filldraw[fill=white] (11.160,-6.400) circle (1.7pt);
\filldraw (0.836,-0.600) circle (1.7pt);
\filldraw (2.455,-1.400) circle (1.7pt);
\filldraw (5.396,-3.000) circle (1.7pt);
\filldraw (11.160,-6.200) circle (1.7pt);
\filldraw[fill=white] (1.875,-0.883) +(-1.7pt,-1.7pt) rectangle +(1.7pt,1.7pt);
\filldraw[fill=white] (3.245,-1.683) +(-1.7pt,-1.7pt) rectangle +(1.7pt,1.7pt);
\filldraw[fill=white] (6.120,-3.283) +(-1.7pt,-1.7pt) rectangle +(1.7pt,1.7pt);
\filldraw (2.021,-1.000) +(-1.7pt,-1.7pt) rectangle +(1.7pt,1.7pt);
\filldraw (3.451,-1.800) +(-1.7pt,-1.7pt) rectangle +(1.7pt,1.7pt);
\filldraw (4.287,-2.200) +(-1.7pt,-1.7pt) rectangle +(1.7pt,1.7pt);
\filldraw (6.331,-3.400) +(-1.7pt,-1.7pt) rectangle +(1.7pt,1.7pt);
\filldraw (7.166,-3.800) +(-1.7pt,-1.7pt) rectangle +(1.7pt,1.7pt);
\filldraw (8.638,-4.600) +(-1.7pt,-1.7pt) rectangle +(1.7pt,1.7pt);
\filldraw[fill=white] (0.576,-4.640) circle (1.7pt);
\node[right,inner sep=5pt] at (0.576,-4.640) {(i)};
\filldraw (0.576,-5.160) circle (1.7pt);
\node[right,inner sep=5pt] at (0.576,-5.160) {(ii)};
\filldraw[fill=white] (0.576,-5.680) +(-1.7pt,-1.7pt) rectangle +(1.7pt,1.7pt);
\node[right,inner sep=5pt] at (0.576,-5.680) {(iii)};
\filldraw (0.576,-6.200) +(-1.7pt,-1.7pt) rectangle +(1.7pt,1.7pt);
\node[right,inner sep=5pt] at (0.576,-6.200) {(iv)};
\draw[thin,decorate,decoration={brace,mirror,amplitude=4pt}] (8.700,-4.680) -- (11.110,-4.680);
\node[below,inner sep=1pt] at (9.905,-4.860) {range};
\node[left,inner sep=2pt] (ini) at (7.600,-5.250) {initial candidate};
\draw[thin,->] (ini.east) -- (8.550,-4.660);
\node[left,inner sep=2pt] (fin) at (9.700,-6.300) {final candidate};
\draw[thin,->] (fin.east) -- (11.060,-6.205);
\node[below=14pt] at (5.940,-6.800) {$N$};
\node[rotate=90,above=22pt] at (0.000,-3.400) {$d(N)$};
\end{tikzpicture}
\caption{The minimum distance $d(N)$ for $2\le N\le2^{33}$ (solid line) and the bounds $\frac12N^{-1}<d(N)<2^{1/4}N^{-3/4}$ of Theorem~\ref{thm:bounds} (dashed lines), in logarithmic scales. A mark at $(q+1,d(q+1))$ shows a drop at a candidate $(p,q)$ of the family \textup{(i)}, \textup{(ii)}, \textup{(iii)} or \textup{(iv)} in~\eqref{cand}. The drop at the pair $(1,2)$, seen at $N=3$, has no mark: this pair is not a candidate, and Theorem~\ref{thm:conj} concerns $q\ge4$. The brace marks one range of Table~\ref{tab:main}, the range (d) with $v=4$. Its initial candidate is \textup{(iv)}$_{4,3}$ and its final candidate is \textup{(ii)}$_5$.}\label{fig:drops}
\end{figure}
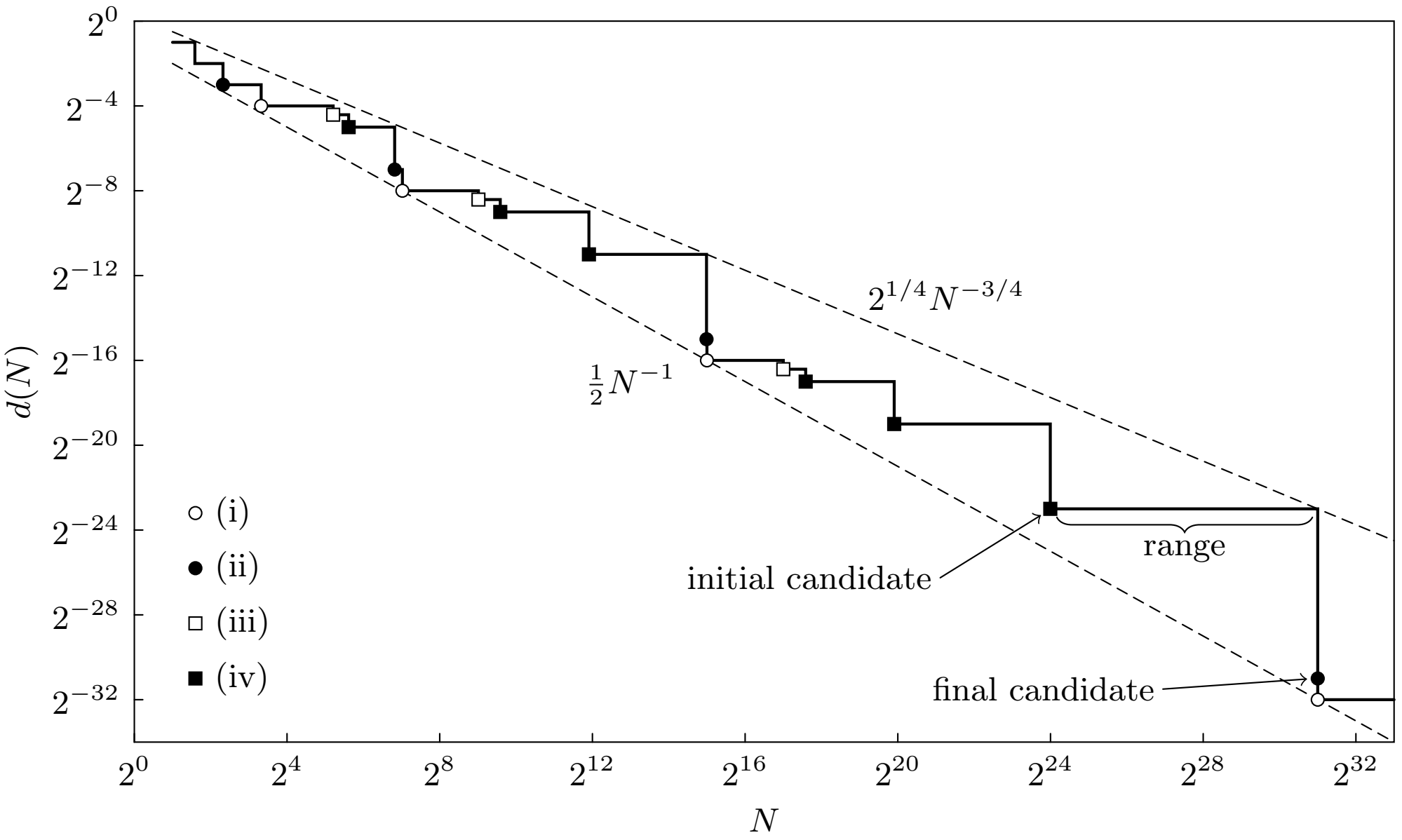

In Table~\ref{tab:main} below, the first two lines contain no parameter, the lines (a)--(e) depend on $v$, and (c) also on $w$. A \emph{range} is one of the first two lines, or one of the lines (a)--(e) with fixed values of its parameters. It consists of two integers $N_0$, $N_1$, a number $\delta$ and, in (a)--(e), two candidates: the \emph{initial candidate}, with the larger index $N_0-1$, and the \emph{final candidate}, with the larger index $N_1$. The range in the second line has only a final candidate. An integer $N$ \emph{lies in} a range if $N_0\le N\le N_1$. One range and its two candidates are marked in Figure~\ref{fig:drops}.

\begin{theorem}\label{thm:table}
For every $N\ge2$ the minimum distance $d(N)$ is given by Table~\ref{tab:main}: if $N_0\le N\le N_1$ in some range, then $d(N)=\delta$. Every $N\ge2$ lies in exactly one range.
\end{theorem}

For $N=2^m$ the value of $d(N)$ is due to Suzuki~\cite[Theorem~1.1]{suzuki}. For general $N$ an upper bound is given in~\cite[Section~4]{suzuki}. To our knowledge, Theorem~\ref{thm:table} is the first determination of $d(N)$ for every $N\ge2$.

\begin{table}[ht]
\caption{The minimum distance: $d(N)=\delta$ for $N_0\le N\le N_1$, where $V=2^v$ and $W=2^w$. The last two columns contain the initial candidate, with the larger index $N_0-1$, and the final candidate, with the larger index $N_1$.}\label{tab:main}
\centering\small
\begin{tabular}{@{}cllllll@{}}
\toprule
& $N_0$ & $N_1$ & $\delta$ & parameters & initial & final\\
\midrule
& $2$ & $2$ & $2^{-1}$ & & &\\
& $3$ & $4$ & $2^{-2}$ & & & (ii)$_2$\\
(a)& $2^{V-1}+2$ & $2^{V+1}+4$ & $2^{-V}$ & $v\ge2$ & (i)$_v$ & (iii)$_v$\\
(b)& $2^{V+1}+5$ & $2^{V+2}-2^V$ & $3\cdot2^{-V-2}$ & $v\ge2$ & (iii)$_v$ & (iv)$_{v,1}$\\
(c)& $2^{V+W}-2^V+1$ & $2^{V+2W}-2^V$ & $2^{-V-W+1}$ & $1\le w\le v-2$ & (iv)$_{v,w}$ & (iv)$_{v,w+1}$\\
(d)& $2^{3V/2}-2^V+1$ & $2^{2V-1}-2^V$ & $2^{-3V/2+1}$ & $v\ge2$ & (iv)$_{v,v-1}$ & (ii)$_{v+1}$\\
(e)& $2^{2V-1}-2^V+1$ & $2^{2V-1}+1$ & $2^{-2V+1}$ & $v\ge1$ & (ii)$_{v+1}$ & (i)$_{v+1}$\\
\bottomrule
\end{tabular}
\end{table}

\begin{theorem}\label{thm:bounds}
For every $N\ge2$
\[
\frac1{4N}<\rho(N)<2^{-3/4}N^{-3/4},\qquad\text{that is,}\qquad\frac1{2N}<d(N)<2^{1/4}N^{-3/4}.
\]
Both constants are best possible:
\[
\limsup_{N\to\infty}N^{3/4}\rho(N)=2^{-3/4},\qquad\liminf_{N\to\infty}N\rho(N)=\tfrac14 .
\]
\end{theorem}

Figure~\ref{fig:drops} shows $d(N)$, the two bounds and the drops. For $N\ge64$ the upper bound with $\le$ in place of $<$ is~\cite[Corollary~1.3]{suzuki}, and a lower bound by a constant times $N^{-1}$ was known to Sobol' and Shukhman, see~\cite[Section~1]{goda}. The upper bound for $2\le N<64$, the strict inequality and the two limits are added here.

We also count the drops. For $N\ge2$ let $D(N)$ be the number of integers $q$ with $2\le q<N$ and $d(q+1)<d(q)$, that is, the number of strict decreases in the sequence $d(2),d(3),\dots,d(N)$. Such an integer $q$ is the larger index of every pair at which the minimum distance drops from $d(q)$ to $d(q+1)$.

\begin{corollary}\label{cor:count}
As $N\to\infty$,
\[
D(N)=\tfrac12(\log_2\log_2N)^2+O(\log_2\log_2N).
\]
\end{corollary}

The three theorems and the corollary reduce to one statement on pairs, Proposition~\ref{prop:key}: if $p<q\le N_1$ for a range (a)--(e) of Table~\ref{tab:main}, and $x_p$ and $x_q$ are closer than the value $\delta$ of this range, then $(p,q)$ is the final candidate of this range. For the upper bound in Theorem~\ref{thm:bounds} we also use Suzuki's bound for $N=2^m$~\cite[Corollary~1.2]{suzuki}. The formula for $\rho(2^m)$~\cite[Theorem~1.1]{suzuki} does not imply the proposition: if $2^m$ is the last power of two in a range, it gives $\norm{x_p-x_q}\ge\delta$ for $q<2^m$, but the final candidate has $q>2^m$, and the ranges (b) contain no power of two.

To prove the proposition, we split the binary digits of $p$ and $q$ into $V$ low and $L$ high digits, see Section~\ref{sec:split}. If $x_p$ and $x_q$ are close, then in each coordinate the $V$ leading digits of the two points form consecutive integers, and the high digits of $p$ and $q$ satisfy two inequalities, one for these digits and one for their images under the smaller matrix $P_L$. These are the second inequality in~\eqref{xcarry} and the inequality in~\eqref{caseS} or~\eqref{caseO} of Lemma~\ref{lem:split}. In (c) we have $L=2W$, in (d) we have $L=V$, and these inequalities leave, after a translation, only four vectors, which $P_L$ permutes (Lemma~\ref{lem:K}); in (a) and (b) we have $L=2$, and $\F^2$ has only four vectors; the ranges (e) are treated directly at the end of Section~\ref{sec:proof}. The block structure of $P_m$ (Lemma~\ref{lem:pascal}) and the comparison of the digits of two nearby numbers (Lemma~\ref{lem:step}) are used as in~\cite[Section~3]{suzuki}. The reduction to $P_L$ (Lemma~\ref{lem:split}) and the solution of the inequalities (Lemmas~\ref{lem:coreopp} and~\ref{lem:coresame}) are new.

We add a remark on applications. In computer graphics the colours of the pixels of an image are integrals, which are approximated by sampling, and the Sobol' sequence is widely used for this purpose~\cite[Sections~1 and~2.3]{kwb}. A large minimum distance is a common criterion in the search for two-dimensional digital nets and sequences in base~$2$ for rendering~\cite[Section~4.1]{ashw}. Table~\ref{tab:main} gives, for every $N\ge2$, the minimum distance of the first $N$ points in the maximum norm, and the Euclidean minimum distance of these points lies between $d(N)$ and $\sqrt2\,d(N)$. We do not treat digitally scrambled sequences and dimensions $s\ge3$; Suzuki~\cite[Section~5]{suzuki} names both as directions for future work.

\section{Reduction to a statement on pairs}\label{sec:reduction}

\begin{proposition}\label{prop:key}
Consider a range {\rm(a)}--{\rm(e)} of Table~\ref{tab:main}. If $0\le p<q\le N_1$ and $\norm{x_p-x_q}<\delta$, then $(p,q)$ is the final candidate of this range; in particular, $q=N_1$.
\end{proposition}

The proof occupies Sections~\ref{sec:digits}--\ref{sec:proof}. In this section we derive the three theorems and Corollary~\ref{cor:count} from it. The first five points are
\begin{equation}\label{small}
x_0=(0,0),\quad x_1=(\tfrac12,\tfrac12),\quad x_2=(\tfrac14,\tfrac34),\quad x_3=(\tfrac34,\tfrac14),\quad x_4=(\tfrac18,\tfrac58).
\end{equation}

\begin{proof}[Proof of Theorem~\ref{thm:table}]
By~\eqref{small}, $d(2)=\frac12$ and $d(3)=d(4)=\frac14$. Let $N_0\le N\le N_1$ in a range (a)--(e). By~\eqref{cand}, the initial candidate has distance $\delta$ and larger index $N_0-1<N$, so $d(N)\le\delta$. All pairs $p<q<N$ have $q<N_1$, so $d(N)\ge\delta$ by Proposition~\ref{prop:key}.

It remains to show that the ranges (a)--(e) partition the integers $N\ge5$. We list them as
\[
\text{(e)}_{v=1};\qquad \text{(a)},\ \text{(b)},\ \text{(c)}_{w=1},\dots,\text{(c)}_{w=v-2},\ \text{(d)},\ \text{(e)}\quad\text{for }v=2,3,\dots
\]
For $v=2$ there is no range (c). The first range is $5\le N\le9$. In this list each range begins at the end of the previous one plus $1$, since the final candidate of a range is the initial candidate of the next one, see the last two columns of Table~\ref{tab:main}. Moreover, $N_0\le N_1$ in every range. In (b) this holds because $2^V\ge16$, in (d) because $3V/2<2V-1$, and in the other ranges it is immediate. As $N_1\to\infty$, every $N\ge5$ lies in exactly one range.
\end{proof}

\begin{proof}[Proof of Theorem~\ref{thm:conj}]
By~\eqref{small}, $\norm{x_2-x_4}=\frac18$ and all other pairs among $x_0,\dots,x_4$ have distance at least $\frac14$. So for $q=4$ the two conditions hold for $p=2$ only, and $(2,4)$, which is (ii)$_2$, is the only candidate with $q=4$.

Let $q\ge5$. By the last column of Table~\ref{tab:main}, the candidates with $q\ge5$ are exactly the final candidates of the ranges (a)--(e). By~\eqref{cand}, the distance of the final candidate is
\begin{equation}\label{closing}
\text{(a)}\ \tfrac34\delta,\qquad\text{(b)}\ \tfrac23\delta,\qquad\text{(c)}\ 2^{-W}\delta,\qquad\text{(d)}\ 2^{-V/2}\delta,\qquad\text{(e)}\ \tfrac12\delta ,
\end{equation}
so it is less than $\delta$.

Let $(p,q)$ be the final candidate of a range (a)--(e), so that $q=N_1$. Then $d(q)=\delta$ by Theorem~\ref{thm:table}, and by Proposition~\ref{prop:key} all other pairs with larger index at most $q$ have distance at least $\delta$. Hence $d(q+1)=\norm{x_p-x_q}<\delta=d(q)$ by~\eqref{closing}.

Conversely, let $d(q+1)<d(q)$ and $\norm{x_p-x_q}=d(q+1)$. By Theorem~\ref{thm:table}, $N=q$ lies in a range (a)--(e) with $d(q)=\delta$. Then $q\le N_1$ and $\norm{x_p-x_q}<\delta$, so $(p,q)$ is the final candidate of this range by Proposition~\ref{prop:key}.
\end{proof}

\begin{proof}[Proof of Theorem~\ref{thm:bounds}]
\emph{Lower bound.} Let $2^{m-1}<N\le2^m$. The first coordinates of $x_0,\dots,x_{N-1}$ are distinct multiples of $2^{-m}$. So $d(N)\ge2^{-m}>\frac1{2N}$.

\emph{Upper bound.} Let $2^m\le N<2^{m+1}$ with $m\ge1$. If $m\ne1,5$, then $\rho(2^m)\le2^{-3m/4-3/2}$ by~\cite[Corollary~1.2]{suzuki}. As $\rho$ is nonincreasing,
\[
N^{3/4}\rho(N)<2^{3(m+1)/4}\,2^{-3m/4-3/2}=2^{-3/4}.
\]
For $m=1$ and $m=5$ we show the equivalent inequality $N^3\rho(N)^4<2^{-3}$. If $m=1$, then $N\le3$ and $\rho(N)\le\rho(2)=\frac14$, so $N^3\rho(N)^4\le27/256<2^{-3}$. If $m=5$, then Table~\ref{tab:main} with $v=2$ gives $\rho(N)\le2^{-5}$ for $32\le N\le48$ and $\rho(N)\le\rho(49)=2^{-6}$ for $49\le N<64$. So $N^3\rho(N)^4$ is at most $48^3\cdot2^{-20}<2^{-3}$ or less than $2^{18}\cdot2^{-24}<2^{-3}$, respectively.

\emph{Limits.} Put $A=2^V$. At $N=N_1$ in range (d) of Table~\ref{tab:main}, $N^3\rho(N)^4=(\frac12-\frac1A)^3\to\frac18$ as $v\to\infty$, so $N^{3/4}\rho(N)\to2^{-3/4}$. At $N=N_0$ in range (a),
\[
N\rho(N)=\Bigl(\frac A2+2\Bigr)\frac1{2A}=\frac14+\frac1A\longrightarrow\frac14 .
\]
Together with the two bounds this gives the upper and the lower limit.
\end{proof}

\begin{proof}[Proof of Corollary~\ref{cor:count}]
By Theorem~\ref{thm:table}, $d$ is constant on each range, and $d(3)<d(2)$. The second range and the ranges (a)--(e) have a final candidate, and these candidates have the larger index $N_1\ge4$. So Theorem~\ref{thm:conj} gives $d(N_1+1)<d(N_1)$ for these ranges. Hence $D(N)$ is the number of ranges that precede the range of $N$. Two ranges precede the range (e) with $v=1$. For $k\ge2$, there are $k+2$ ranges from the range (e) with $v=k-1$ up to, but not including, the range (e) with $v=k$: this first range (e), one range of each of the kinds (a), (b) and (d), and $k-2$ ranges (c). So at the end of the range (e) with parameter $v\ge1$ we have
\begin{equation}\label{count}
D(2^{2V-1}+1)=2+\sum_{k=2}^v(k+2)=\tfrac12(v^2+5v-2).
\end{equation}
Let $N\ge9$, and let $v\ge1$ be the integer with $2^{2V-1}+1\le N<2^{4V-1}+1$. Since $D$ is nondecreasing, \eqref{count} for $v$ and for $v+1$ gives $D(N)=\frac12v^2+O(v)$. Moreover, $2^V<N\le2^{4V}$, so $v<\log_2\log_2N\le v+2$. This proves the corollary.
\end{proof}

\section{Digits and Pascal's matrix}\label{sec:digits}

This section collects the facts on digits and on $P_m$ that we need for Proposition~\ref{prop:key}. The entries of a vector $u\in\F^m$ are $u_0,\dots,u_{m-1}$. Put
\[
\val u=\sum_{i<m}u_i2^{m-1-i}=2^m\phi(u),
\]
the integer with the binary digits $u_0,\dots,u_{m-1}$, where $u_0$ is the leading digit. Let
\[
\one=(1,\dots,1),\qquad\e=(0,\dots,0,1)
\]
in $\F^m$. We write $\one_m$, $\e_m$ if the length is not clear from the context. Then
\begin{equation}\label{rules}
\val{\one+u}=2^m-1-\val u,\qquad
\val{u+\e}=\begin{cases}\val u+1,&u_{m-1}=0,\\\val u-1,&u_{m-1}=1.\end{cases}
\end{equation}
By~\eqref{sobol}, for $p,q<2^m$,
\begin{equation}\label{D}
2^m\norm{x_p-x_q}=\max\bigl(|\val{\vec p}-\val{\vec q}|,\ |\val{P_m\vec p}-\val{P_m\vec q}|\bigr).
\end{equation}
For $z\in\F^L$ with $L\le V$ let $\bar z=(z,0,\dots,0)\in\F^V$. A vector $u\in\F^{V+L}$ is written as $u=(u'\,|\,u'')$ with $u'\in\F^V$ and $u''\in\F^L$.

\begin{lemma}\label{lem:pascal}
Let $V=2^v$ with $v\ge1$, $1\le L\le V$ and $m\ge1$.
\begin{enumerate}
\item[(P1)] $P_{V+L}u=\bigl(P_Vu'+\overline{P_Lu''}\,\big|\,P_Lu''\bigr)$ for $u\in\F^{V+L}$.
\item[(P2)] $P_m^2$ is the identity, and $P_V\bar z=\overline{P_Lz}$ for $z\in\F^L$.
\item[(P3)] $P_V\one=\e$ and $P_V\e=\one$.
\item[(P4)] $(P_mu)_{m-1}=u_{m-1}$ for $u\in\F^m$, and $(P_Vu)_{V-2}=u_{V-2}+u_{V-1}$ for $u\in\F^V$.
\end{enumerate}
\end{lemma}
\begin{proof}
We use~\cite[Lemma~3.1(iv)--(vi)]{suzuki}, where rows and columns are numbered from $1$. By item~(v) and since $P_{2V}$ is upper triangular,
\[
P_{2V}=\begin{pmatrix}P_V&P_V\\0&P_V\end{pmatrix}.
\]
The leading $V+L$ rows and columns give (P1), because $P_V$ is upper triangular with the leading block $P_L$. This also gives the second statement of (P2). The matrix $P_m$ represents $f(T)\mapsto f(T+1)$ on the polynomials over $\F$ of degree less than $m$, in the basis $1,T,\dots,T^{m-1}$, and $f(T+1+1)=f(T)$. So $P_m^2$ is the identity. Item~(vi) is $P_V\one=\e$, and $P_V\e=\one$ follows by (P2). In (P4), the first equation holds because $P_m$ is upper triangular with ones on the diagonal, and the second one is item~(iv).
\end{proof}

\begin{lemma}\label{lem:step}
Let $a,b\in\F^m$ with $\val b=\val a+1$. Then there are $0\le k<m$ and $z\in\F^k$ with
\[
a=(z,0,1,\dots,1),\qquad b=(z,1,0,\dots,0).
\]
In particular, $a+b=(0,\dots,0,1,\dots,1)$ with $k$ zeros. If $a_{m-1}=0$, then $a+b=\e$.
\end{lemma}
\begin{proof}
Let $k$ be the position of the last $0$ of $a$. It exists because $\val a<2^m-1$. Adding $1$ to $\val a$ changes exactly the digits from $k$ on. If $a_{m-1}=0$, then $k=m-1$.
\end{proof}

\section{Low and high digits of a close pair}\label{sec:split}

We show that the high digits of the indices of two close points satisfy inequalities for the smaller matrix $P_L$. Let $V=2^v$ with $v\ge1$, and let $1\le L\le V$. The digit vector $g=\vec n\in\F^{V+L}$ of an integer $n<2^{V+L}$ splits as $g=(g'\,|\,g'')$, where $g'$ is the digit vector of $n\bmod2^V$ and $g''$ is the digit vector of $\lfloor n/2^V\rfloor$. We call these two integers the \emph{low part} and the \emph{high part} of $n$. Put
\[
\ima g=P_{V+L}\,g=(\ima g'\,|\,P_Lg''),\qquad \ima g'=P_Vg'+\overline{P_Lg''},
\]
where the second equality for $\ima g$ is Lemma~\ref{lem:pascal}(P1). Then
\begin{equation}\label{split}
\val g=2^L\val{g'}+\val{g''},\qquad\val{\ima g}=2^L\val{\ima g'}+\val{P_Lg''}.
\end{equation}

\begin{lemma}\label{lem:split}
Let $p\ne q$ be less than $2^{V+L}$, and let $c\le2^L$ be an integer with $2^{V+L}\norm{x_p-x_q}<c$. If $L=V$, let also $p,q<2^{2V-1}$. Then the digit vectors of $p$ and $q$ can be named $g$ and $h$ in such a way that
\begin{equation}\label{xcarry}
\val{h'}=\val{g'}+1,\qquad\val{h''}+2^L<\val{g''}+c,
\end{equation}
and that one of the following holds:
\begin{align}
\val{\ima h'}&=\val{\ima g'}+1,&\val{P_Lh''}+2^L&<\val{P_Lg''}+c;\tag{S}\label{caseS}\\
\val{\ima g'}&=\val{\ima h'}+1,&\val{P_Lg''}+2^L&<\val{P_Lh''}+c.\tag{O}\label{caseO}
\end{align}
\end{lemma}
\begin{proof}
If $2^L\alpha+\beta$ and $2^L\alpha'+\beta'$ with integers $\alpha,\alpha'$ and $0\le\beta,\beta'<2^L$ differ by less than $c\le2^L$, then $|\alpha-\alpha'|\le1$, and $\alpha'=\alpha+1$ implies $\beta'+2^L<\beta+c$. By~\eqref{D} and~\eqref{split}, this applies to $\val g$ and $\val h$ and also to $\val{\ima g}$ and $\val{\ima h}$, where $g$ is the digit vector of one of the numbers $p,q$ and $h$ that of the other. It remains to show that $\val{g'}\ne\val{h'}$ and $\val{\ima g'}\ne\val{\ima h'}$. Then we choose the names such that $\val{h'}=\val{g'}+1$, which gives~\eqref{xcarry}. The integers $\val{\ima g'}$ and $\val{\ima h'}$ also differ by exactly $1$. If the second one is larger, \eqref{caseS} holds, otherwise \eqref{caseO} holds.

By Lemma~\ref{lem:pascal}(P4), the last entry of $P_Vg'$ is $g_{V-1}$. The last entry of $\overline{P_Lg''}$ is $0$ if $L<V$. If $L=V$, it is $g_{2V-1}$, which is $0$ because $p,q<2^{2V-1}$. So
\begin{equation}\label{parity}
\ima g_{V-1}=g_{V-1},\qquad\ima h_{V-1}=h_{V-1}.
\end{equation}
Hence $\val{g'}\equiv\val{\ima g'}$ and $\val{h'}\equiv\val{\ima h'}$ modulo $2$. As both differences are at most $1$ in absolute value, $\val{g'}=\val{h'}$ if and only if $\val{\ima g'}=\val{\ima h'}$. Suppose that both equalities hold. Then $g'=h'$ and $\ima g'=\ima h'$, so $P_Lg''=P_Lh''$, and $g''=h''$ by Lemma~\ref{lem:pascal}(P2). This contradicts $p\ne q$.
\end{proof}

\begin{lemma}\label{lem:opp}
If $L\le V-2$, then \eqref{caseS} is impossible in Lemma~\ref{lem:split}.
\end{lemma}
\begin{proof}
Suppose that \eqref{caseS} holds. We apply Lemma~\ref{lem:step} to $g',h'$ and to $\ima g',\ima h'$. For two consecutive integers the last digits differ, and the digits before the last ones differ if and only if the last digit of the smaller integer is $1$. With~\eqref{parity} we get
\[
g_{V-1}+h_{V-1}=1,\qquad g_{V-2}+h_{V-2}=g_{V-1},\qquad\ima g_{V-2}+\ima h_{V-2}=\ima g_{V-1}=g_{V-1}.
\]
As $L\le V-2$, the entry $V-2$ of $\overline{P_Lg''}$ is $0$, so $\ima g_{V-2}=g_{V-2}+g_{V-1}$ by Lemma~\ref{lem:pascal}(P4), and likewise for $h$. The left side of the third equation is therefore $(g_{V-2}+h_{V-2})+(g_{V-1}+h_{V-1})=g_{V-1}+1$, a contradiction.
\end{proof}

We call a vector $u\in\F^m$ \emph{nonincreasing} if $u=(1,\dots,1,0,\dots,0)$, where the number of ones or of zeros may be $0$.

\begin{lemma}\label{lem:shape}
Let $L<V$, let \eqref{caseO} hold in Lemma~\ref{lem:split}, and let $\eta=g''+h''\in\F^L$. Then
\begin{enumerate}
\item[(1)] $P_L\eta$ is nonincreasing, or
\item[(2)] $\eta$ is nonincreasing, and $g'+h'=\one+\bar\eta$.
\end{enumerate}
\end{lemma}
\begin{proof}
By definition, $\ima g'+\ima h'=P_V(g'+h')+\overline{P_L\eta}$.

Let $g_{V-1}=0$. Then $g'+h'=\e$ by Lemma~\ref{lem:step}, and $P_V\e=\one$. As $\val{\ima g'}=\val{\ima h'}+1$, Lemma~\ref{lem:step} also gives $\ima g'+\ima h'=(0,\dots,0,1,\dots,1)$. So $\overline{P_L\eta}=\one+(0,\dots,0,1,\dots,1)=(1,\dots,1,0,\dots,0)$, which implies (1).

Let $g_{V-1}=1$. Then $h_{V-1}=0$, and $\ima h_{V-1}=0$ by~\eqref{parity}. As $\val{\ima h'}$ is the smaller integer in \eqref{caseO}, Lemma~\ref{lem:step} gives $\ima g'+\ima h'=\e$. So $P_V(g'+h')=\e+\overline{P_L\eta}$. We apply $P_V$ and get $g'+h'=\one+\bar\eta$ by Lemma~\ref{lem:pascal}(P2),(P3). By Lemma~\ref{lem:step} the left side has the form $(0,\dots,0,1,\dots,1)$. So $\bar\eta$ and $\eta$ are nonincreasing, and (2) holds.
\end{proof}

\section{The inequalities for the high digits}\label{sec:core}

In this section we solve the inequalities of Lemma~\ref{lem:split} for
\[
W=2^w,\quad w\ge1,\qquad L=2W,\qquad M=2^W\ge4,\qquad c=2M .
\]
Then $2^L=M^2$. As $L$ is a power of two, Lemma~\ref{lem:pascal} applies with $L$ in place of $V$, and also with both $V$ and $L$ replaced by $W$. For $\varepsilon,t\in\F$ let
\[
\kappa(\varepsilon,t)=(\varepsilon\e_W\,|\,t\one_W+\varepsilon\e_W)\in\F^L .
\]

\begin{lemma}\label{lem:K}
If $r\in\F^L$ satisfies $\val r<2M$ and $\val{P_Lr}<2M$, then $r=\kappa(\varepsilon,t)$ for some $\varepsilon,t\in\F$. Moreover, $P_L\kappa(\varepsilon,t)=\kappa(t,\varepsilon)$, and
\begin{equation}\label{values}
\begin{array}{c|cccc}
r & \kappa(0,0)&\kappa(1,0)&\kappa(0,1)&\kappa(1,1)\\\hline
\val r&0&M+1&M-1&2M-2\\
\val{r+\e}&1&M&M-2&2M-1
\end{array}
\end{equation}
\end{lemma}
\begin{proof}
As $2M=2^{W+1}$, the first $2W-(W+1)=W-1$ entries of $r$ and of $P_Lr$ vanish. So $r=(\varepsilon\e_W\,|\,z)$ with $\varepsilon\in\F$ and $z\in\F^W$. By Lemma~\ref{lem:pascal}(P1),(P3), the first half of $P_Lr$ is $\varepsilon\one_W+P_Wz$. Its first $W-1$ entries vanish, so $P_Wz=\varepsilon\one_W+t\e_W$ for some $t\in\F$. Applying $P_W$ we get $z=\varepsilon\e_W+t\one_W$, that is, $r=\kappa(\varepsilon,t)$. The same computation gives
\[
P_L\kappa(\varepsilon,t)=(t\e_W\,|\,\varepsilon\one_W+t\e_W)=\kappa(t,\varepsilon).
\]
The first line of~\eqref{values} follows from $\val{\e_W}=1$, $\val{\one_W}=M-1$ and $\val{\one_W+\e_W}=M-2$, and the second line from~\eqref{rules}, because $M$ is even.
\end{proof}

\begin{lemma}\label{lem:coreopp}
Let $a,b\in\F^L$ with
\[
\val b+M^2<\val a+2M,\qquad\val{P_La}+M^2<\val{P_Lb}+2M .
\]
Then $(a,b)=(\one,\e)$, or $a+b=\one+\e+\kappa(1,0)$, or $a+b=\one+\e+\kappa(0,1)$.
\end{lemma}
\begin{proof}
Put $r=\one+a$ and $s=\e+b$. By Lemma~\ref{lem:pascal}(P3), $P_Lr=\e+P_La$ and $P_Ls=\one+P_Lb$. By~\eqref{rules} the assumptions become
\begin{equation}\label{two}
\val r+\val{s+\e}\le2M-2,\qquad\val{P_Lr+\e}+\val{P_Ls}\le2M-2 .
\end{equation}
Adding $\e$ changes a value by $1$, so $\val r$, $\val s$, $\val{P_Lr}$ and $\val{P_Ls}$ are less than $2M$. By Lemma~\ref{lem:K}, $r$ and $s$ are among the four vectors $\kappa(\varepsilon,t)$. We use the first inequality of~\eqref{two}, the values~\eqref{values} and $M\ge4$.
\begin{itemize}
\item If $r=\kappa(1,1)$, then $\val{s+\e}\le0$, which is impossible.
\item If $r=\kappa(1,0)$, then $\val{s+\e}\le M-3$, so $s=0$.
\item If $r=\kappa(0,1)$, then $\val{s+\e}\le M-1$, so $s=0$ or $s=\kappa(0,1)$. If $s=\kappa(0,1)$, then $P_Lr=P_Ls=\kappa(1,0)$, and the second inequality of~\eqref{two} reads $M+(M+1)\le2M-2$, which is false. So $s=0$.
\item If $r=0$, then $\val{s+\e}\le2M-2$, so $s\ne\kappa(1,1)$.
\end{itemize}
Hence either $r=s=0$, which means $(a,b)=(\one,\e)$, or one of $r,s$ is $0$ and the other one is $\kappa(1,0)$ or $\kappa(0,1)$. In the second case $a+b=\one+\e+r+s$ has the claimed form.
\end{proof}

\begin{lemma}\label{lem:coresame}
Let $a,b\in\F^L$ with $a_{L-1}=b_{L-1}=0$ and
\[
\val b+M^2<\val a+2M,\qquad\val{P_Lb}+M^2<\val{P_La}+2M .
\]
Then $a=\one+\e$ and $b=0$.
\end{lemma}
\begin{proof}
By~\eqref{rules} the assumptions become
\[
\val{\one+a}+\val b\le2M-2,\qquad\val{\one+P_La}+\val{P_Lb}\le2M-2 .
\]
Put $s=\one+a+\e$. The last entry of $\one+a$ is $1$, so $\val s=\val{\one+a}-1$. By Lemma~\ref{lem:pascal}(P3), $P_Ls=\e+P_La+\one$, so $\val{P_Ls}\le\val{\one+P_La}+1\le2M-1$. By Lemma~\ref{lem:K}, $s$ and $b$ are among the vectors $\kappa(\varepsilon,t)$. The last entry of $\kappa(\varepsilon,t)$ is $\varepsilon+t$, and the last entries of $s$ and $b$ are $0$. So $s,b\in\{0,\kappa(1,1)\}$. As $\val s+1+\val b\le2M-2=\val{\kappa(1,1)}$ by~\eqref{values}, we get $s=b=0$.
\end{proof}

\section{Proof of Proposition~\ref{prop:key}}\label{sec:proof}

Let $p<q\le N_1$ and $\norm{x_p-x_q}<\delta$ in one of the ranges (a)--(e). We have to show that $(p,q)$ is the final candidate of the range.

In the ranges (a)--(d) we write $\delta=c\,2^{-(V+L)}$ as follows. In the ranges (c) and (d), $W=2^w$ and $M=2^W$ as in Section~\ref{sec:core}, where $w=v-1$ in range (d).
\[
\begin{array}{c|cccc}
&\text{(a)}&\text{(b)}&\text{(c)}&\text{(d)}\\\hline
L&2&2&2W&2W\\
c&4&3&2M&2M
\end{array}
\]
Then $c\le2^L$ and $q\le N_1<2^{V+L}$. In the ranges (a)--(c) we have $L\le V-2$, since $v\ge2$ in (a), (b) and $4W\le V$ in (c). In range (d) we have $L=V$ and $q\le N_1<2^{2V-1}$. So Lemma~\ref{lem:split} applies and gives the names $g,h$ for the digit vectors of $p$ and $q$. In the ranges (a)--(c), \eqref{caseO} holds by Lemma~\ref{lem:opp}. We say that $g$ \emph{belongs to} $q$ if $g$ is the digit vector of $q$, and similarly for $h$ and for $p$. We use the following remark:
\begin{equation}\label{lowzero}
\text{if $g$ belongs to $q$ and the low part of $q$ is $0$, then the low part of $p$ is $2^{V-1}$.}
\end{equation}
Indeed, $\val{g'}=0$ and $\val{h'}=1$ by~\eqref{xcarry}, so $h'=\e_V$.

\subsection*{Range (c)}
By~\eqref{xcarry} and \eqref{caseO}, $a=g''$ and $b=h''$ satisfy the assumptions of Lemma~\ref{lem:coreopp}. We claim that $\eta=g''+h''$ is neither $\one+\e+\kappa(1,0)$ nor $\one+\e+\kappa(0,1)$. By Lemmas~\ref{lem:pascal}(P3) and~\ref{lem:K}, $P_L$ exchanges these two vectors. The first one has the entry $0$ in position $W-1$ and the entry $1$ in position $W$. The second one has the entry $0$ in position $W$ and the entry $1$ in position $2W-1>W$. So neither of them is nonincreasing, whereas $\eta$ or $P_L\eta$ is nonincreasing by Lemma~\ref{lem:shape}. This proves the claim. So $g''=\one$ and $h''=\e$ by Lemma~\ref{lem:coreopp}. These are the high parts $2^{2W}-1$ and $2^{2W-1}$. The first one is larger, so $g$ belongs to $q$, and
\[
q\ge(2^{2W}-1)2^V=2^{V+2W}-2^V=N_1 .
\]
So $q=N_1$, and the low part of $q$ is $0$. By~\eqref{lowzero}, $p=2^{V+2W-1}+2^{V-1}$. This is the candidate (iv)$_{v,w+1}$ in~\eqref{cand}.

\subsection*{Range (d)}
As $p,q<2^{2V-1}$, the last entries of $a=g''$ and $b=h''$ are $0$. Suppose that \eqref{caseO} holds. Then Lemma~\ref{lem:coreopp} applies. The last entry of $a$ is $0$, so $a\ne\one$. The last entry of $a+b$ is $0$, but the last entry of $\one+\e+\kappa(1,0)$ and of $\one+\e+\kappa(0,1)$ is $1$. This is a contradiction. So \eqref{caseS} holds, and Lemma~\ref{lem:coresame} gives $g''=\one+\e$ and $h''=0$. These are the high parts $2^{V-1}-1$ and $0$. So $g$ belongs to $q$, and
\[
q\ge(2^{V-1}-1)2^V=2^{2V-1}-2^V=N_1 .
\]
So $q=N_1$, and the low part of $q$ is $0$. By~\eqref{lowzero}, $p=2^{V-1}$. This is the candidate (ii)$_{v+1}$.

\subsection*{Ranges (a) and (b)}
Here $L=2$. By~\eqref{xcarry} and \eqref{caseO},
\begin{equation}\label{four}
\val{g''}-\val{h''}\ge5-c,\qquad\val{P_2h''}-\val{P_2g''}\ge5-c .
\end{equation}
As $P_2(a_0,a_1)=(a_0+a_1,a_1)$, the four vectors $a\in\F^2$ have the following values. The last line is the high part with the digit vector $a$.
\[
\begin{array}{c|cccc}
a&(0,0)&(0,1)&(1,0)&(1,1)\\\hline
\val a&0&1&2&3\\
\val{P_2a}&0&3&2&1\\
a_0+2a_1&0&2&1&3
\end{array}
\]

In range (b), $c=3$, and~\eqref{four} holds only for $g''=(1,1)$, $h''=(0,1)$. The high parts are $3$ and $2$. So $g$ belongs to $q$, and $q\ge3\cdot2^V=N_1$. Hence $q=N_1$, and the low part of $q$ is $0$. By~\eqref{lowzero}, $p=2^{V+1}+2^{V-1}$. This is the candidate (iv)$_{v,1}$.

In range (a), $c=4$, and~\eqref{four} holds only for
\[
(g'',h'')=\bigl((1,1),(0,1)\bigr),\quad\bigl((1,1),(1,0)\bigr),\quad\bigl((1,0),(0,1)\bigr).
\]
In the first two cases the high part belonging to $g$ is $3$ and the other one is smaller. So $q\ge3\cdot2^V>2^{V+1}+4=N_1$, a contradiction. In the last case the high parts are $1$ and $2$. So $g$ belongs to $p$ and $h$ to $q$. Here $\eta=g''+h''=(1,1)$ and $P_2\eta=(0,1)$, so (2) holds in Lemma~\ref{lem:shape}, and
\[
g'+h'=\one+\bar\eta=(0,0,1,\dots,1).
\]
By Lemma~\ref{lem:step} there are $z_0,z_1\in\F$ with $g'=(z_0,z_1,0,1,\dots,1)$ and $h'=(z_0,z_1,1,0,\dots,0)$. So $q=2\cdot2^V+4+z_0+2z_1$ with $z_0,z_1$ read as integers. As $q\le N_1=2^{V+1}+4$, we get $z_0=z_1=0$ and $q=N_1$. The low part of $p$ is $\sum_{i=3}^{V-1}2^i=2^V-8$, so $p=2^{V+1}-8$. This is the candidate (iii)$_v$.

\subsection*{Range (e)}
Let $U=2V=2^{v+1}\ge4$. Then $N_1=2^{U-1}+1$ and $\delta=2\cdot2^{-U}$. By~\eqref{D} with $m=U$,
\begin{equation}\label{consec}
|\val{\vec p}-\val{\vec q}|\le1,\qquad|\val{P_U\vec p}-\val{P_U\vec q}|\le1 .
\end{equation}
As $p\ne q$, the integers $\val{\vec p}$ and $\val{\vec q}$ are consecutive. So their last digits, which are the digits $U-1$ of $p$ and $q$, differ. As $p<q\le N_1$, this means $p<2^{U-1}\le q$, and $q$ is $2^{U-1}$ or $2^{U-1}+1$. By Lemma~\ref{lem:pascal}(P4), $\val{P_U\vec p}$ is even and $\val{P_U\vec q}$ is odd, so these integers are consecutive as well. Let $\f=(1,0,\dots,0)\in\F^U$. Since column $0$ of $P_U$ is $\f$, we have $P_U\f=\f$.

Suppose that $q=2^{U-1}$. Then $\vec q=\e$ and $P_U\vec q=\one$ by Lemma~\ref{lem:pascal}(P3). So $\val{P_U\vec q}=2^U-1$ and $\val{P_U\vec p}=2^U-2$, which means $P_U\vec p=\one+\e$ by~\eqref{rules}. We apply $P_U$ and get $\vec p=\e+\one$ by Lemma~\ref{lem:pascal}(P2),(P3). So $\val{\vec p}=2^U-2$, but $\val{\vec q}=1$. This contradicts~\eqref{consec}.

So $q=2^{U-1}+1=N_1$. Then $\vec q=\f+\e$ and $P_U\vec q=\f+\one$. Therefore
\[
\val{\vec q}=2^{U-1}+1,\qquad\val{P_U\vec q}=2^{U-1}-1,\qquad\val{P_U\vec p}\in\{2^{U-1}-2,\,2^{U-1}\}.
\]
If $\val{P_U\vec p}=2^{U-1}-2$, then $P_U\vec p=\one+\f+\e$ by~\eqref{rules}. We apply $P_U$ and get $\vec p=\e+\f+\one$. So $\val{\vec p}=2^{U-1}-2$, which contradicts~\eqref{consec}. Hence $\val{P_U\vec p}=2^{U-1}$. Then $P_U\vec p=\f$, so $\vec p=\f$ and $p=1$. This is the candidate (i)$_{v+1}$, and the proof of Proposition~\ref{prop:key} is complete.\qed

\subsection*{Acknowledgement}
The proofs and the text were developed with assistance from Claude (Anthropic). The author has checked them and takes full responsibility for the content.

\bibliographystyle{amsplain}
\bibliography{references}

@article{suzuki,
  author  = {Suzuki, Kosuke},
  title   = {Exact $\ell^\infty$-separation radius of the {S}obol' sequence in dimension 2},
  journal = {J. Approx. Theory},
  volume  = {321--322},
  year    = {2027},
  pages   = {Paper No. 106356},
  note    = {theorem numbers are those of arXiv:2508.14803v2}
}

@article{goda,
  author  = {Goda, Takashi},
  title   = {The {S}obol' sequence is not quasi-uniform in dimension 2},
  journal = {Proc. Amer. Math. Soc.},
  volume  = {152},
  number  = {8},
  year    = {2024},
  pages   = {3209--3213}
}

@article{dgs,
  author  = {Dick, Josef and Goda, Takashi and Suzuki, Kosuke},
  title   = {On the quasi-uniformity properties of quasi-{M}onte {C}arlo point sets and sequences---{P}art {II}: {D}igital nets and sequences},
  journal = {Math. Comp.},
  year    = {2026},
  note    = {published online, doi:10.1090/mcom/4263; theorem numbers are those of arXiv:2501.18226v2}
}

@misc{gruenschloss,
  author = {Gr{\"u}nschlo{\ss}, Leonhard},
  title  = {Low-discrepancy quasi-uniform digital sequences in every dimension},
  year   = {2026},
  note   = {Preprint, \href{https://hexagonmath.org/2610.00664v1}{hexagon:2610.00664v1}}
}

@article{sobshu,
  author  = {Sobol', I. M. and Shukhman, B. V.},
  title   = {Quasi-random points keep their distance},
  journal = {Math. Comput. Simulation},
  volume  = {75},
  number  = {3--4},
  year    = {2007},
  pages   = {80--86}
}

@article{sobol,
  author  = {Sobol', I. M.},
  title   = {On the distribution of points in a cube and the approximate evaluation of integrals},
  journal = {Zh. Vychisl. Mat. Mat. Fiz.},
  volume  = {7},
  number  = {4},
  year    = {1967},
  pages   = {784--802}
}

@incollection{kwb,
  author    = {Keller, Alexander and W{\"a}chter, Carsten and Binder, Nikolaus},
  title     = {Quasi-{M}onte {C}arlo algorithms (not only) for graphics software},
  booktitle = {Monte {C}arlo and Quasi-{M}onte {C}arlo Methods, {MCQMC} 2022},
  editor    = {Hinrichs, Aicke and Kritzer, Peter and Pillichshammer, Friedrich},
  series    = {Springer Proc. Math. Stat.},
  publisher = {Springer},
  year      = {2024},
  note      = {pp.~373--391; section numbers are those of arXiv:2307.15584v1}
}

@article{ashw,
  author  = {Ahmed, Abdalla G. M. and Skopenkov, Mikhail and Hadwiger, Markus and Wonka, Peter},
  title   = {Analysis and synthesis of digital dyadic sequences},
  journal = {ACM Trans. Graph.},
  volume  = {42},
  number  = {6},
  year    = {2023},
  pages   = {1--17},
  note    = {section numbers are those of arXiv:2306.06925v2}
}
\end{document}